\documentclass[conference]{IEEEtran}
\IEEEoverridecommandlockouts
\usepackage{cite}
\usepackage{amsmath,amssymb,amsfonts}
\usepackage{graphicx}
\usepackage{textcomp}
\usepackage{xcolor}
\usepackage{booktabs}
\usepackage{array}
\usepackage{url}
\usepackage{tikz}
\usetikzlibrary{positioning,arrows.meta,calc}
\usepackage[hidelinks]{hyperref}

\begin{document}

\title{Should LLM Agents Override a Strong Intrusion
Detector? Measuring Corrections and Harms
\thanks{\copyright~2026 IEEE.
Personal use of this material is permitted.
Permission from IEEE must be obtained for all other uses,
in any current or future media, including
reprinting/republishing this material for advertising
or promotional purposes, creating new collective works,
for resale or redistribution to servers or lists,
or reuse of any copyrighted component of this work
in other works.}}

\author{
\IEEEauthorblockN{Mohammad Shafayet Jamil Hossain\textsuperscript{1},
A.B.M. Kamrul Islam Riad\textsuperscript{2},
Mohammad Ishtiaque Khan\textsuperscript{3},\\
Md Minhaz Chowdhury\textsuperscript{4},
Sharaban Tahora\textsuperscript{5},
Sharmin Yeasmin\textsuperscript{6},
Hossain Shahriar\textsuperscript{7},
Alfredo Cuzzocrea\textsuperscript{8,9}}
\IEEEauthorblockA{\footnotesize
\textsuperscript{1}University of West Florida, Pensacola, FL, USA \quad
\textsuperscript{2}Dept. of Computer Science, Yeshiva University, New York, NY, USA\\
\textsuperscript{3}Dept. of Information Technology, Kennesaw State University, Marietta, GA, USA \quad
\textsuperscript{8}iDEA Lab, University of Calabria, Rende, Italy\\
\textsuperscript{9}Department of Computer Science, LIPADE, University of Paris City, Paris, France\\
\textsuperscript{4}East Stroudsburg University of Pennsylvania, East Stroudsburg, PA, USA\\
\textsuperscript{5}Dept. of Intelligent Systems and Robotics, \textsuperscript{6}Dept. of Cybersecurity and IT, and \textsuperscript{7}Center for Cybersecurity and AI,\\
University of West Florida, Pensacola, FL, USA\\[2pt]
\{mh361, st192, sy57\}@students.uwf.edu, hshahriar@uwf.edu, abmkamrul.islamriad@yu.edu,\\
mik30060@gmail.com, mchowdhur1@esu.edu, alfredo.cuzzocrea@unical.it}
}

\maketitle

\begin{abstract}
Large language model (LLM) agents are increasingly proposed as reviewers of machine-learning (ML) alerts in network intrusion detection, yet it is rarely measured whether such a reviewer actually improves the final decision of an already strong detector. This paper reports a controlled stress test, under a pre-specified protocol, on the full CICIDS2017 flow dataset (2,830,743 flows). Five traditional classifiers (ridge logistic regression, random forest, decision tree, naive Bayes, and XGBoost) are trained with a leakage-aware 70/15/15 stratified protocol. XGBoost is selected on validation data and reaches 99.9341\% accuracy, 99.8327\% F1, 0.9979 MCC, and 0.99998 AUC on 424,612 held-out test flows, with only 188 false positives and 92 false negatives. Its decisions are explained with case-level SHAP contributions and then reviewed by two reasoning layers built on the same local Qwen3-4B model: a Normal LLM that reads a fixed case summary, and an Agentic AI that can additionally query four evidence tools (ML evidence, class-level dataset statistics, nearest labeled training neighbors, and cautious security knowledge). All three systems are evaluated on the same 100 confidence-stratified test cases, 97 of which yield parseable labels from every system. The Normal LLM reproduced every XGBoost label. The Agentic AI overrode 18 labels: 2 corrected XGBoost errors and 16 turned correct decisions into errors (correction rate 11.76\%, harm rate 20.00\%, override precision 11.11\%; exact McNemar $p=0.0013$). Accuracy fell from 82.47\% to 68.04\%, false positives rose from 4 to 18, false negatives stayed at 13, the agent underperformed XGBoost in every confidence band, and it needed about 2.4$\times$ the per-case time of the Normal LLM. Tool access and explanations alone therefore do not justify granting an agent final override authority over a high-accuracy detector. We also contribute an evaluation framework that scores reasoning layers by both the corrections they make and the errors they introduce.
\end{abstract}

\begin{IEEEkeywords}
intrusion detection, agentic AI, large language models, XGBoost, SHAP, CICIDS2017, human-AI decision review, false positives
\end{IEEEkeywords}

%=====================================================================
\section{Introduction}
%=====================================================================
Network intrusion detection systems (NIDS) that learn from flow-level features have reached very high benchmark accuracy; gradient-boosted trees in particular routinely separate attack from benign traffic on public flow datasets with error rates well below one percent. At the same time, security operations centers (SOCs) are adopting large language models (LLMs) and, more recently, \emph{agentic} systems that plan, call tools, gather evidence, and return a verdict with a natural-language rationale \cite{li2024idsagent,roy2026agentsoc,li2025gridai}. A natural architecture combines the two: a fast ML detector issues the first decision, and an LLM-based reviewer inspects it, explains it, and may change it.

This architecture raises a question that is easy to state and rarely measured: \emph{if a strong ML model has already classified a flow as Attack or Benign, can an agentic AI system review that decision and make it better?} A reviewer can help by fixing wrong decisions or explaining right ones, but it can also hurt by turning right decisions into wrong ones. Because a strong detector is correct on the overwhelming majority of flows, a reviewer that is even occasionally too willing to disagree meets far more opportunities to cause harm than to help. Judging an agent only by how plausible its explanations sound, or only by the errors it fixes, therefore gives an incomplete and potentially misleading picture.

In analogy terms, the ML detector is a security guard; a \emph{Normal LLM} is a reviewer who only reads the guard's report, and an \emph{Agentic AI} is a reviewer who can also check records and similar past incidents before deciding whether to overrule the guard.

We study this question on the full CICIDS2017 dataset \cite{sharafaldin2018cicids}. Five traditional classifiers are evaluated under the same training, validation, and test framework, and XGBoost \cite{chen2016xgboost}, the strongest on validation data, becomes the primary detector whose labels the LLM layers may keep or change. Both reviewers use the same small, locally hosted model (Qwen3-4B \cite{qwen3}), so differences between them can be attributed to tool access rather than model capacity. The evaluation protocol was fixed before the final-stage LLM outputs were generated: identical case sets for all systems, a fixed output format with a single automatic retry for unparseable responses, no retries for wrong answers, and no manual relabeling.

The findings are negative for the tested configuration, but informative. The Normal LLM was entirely conservative and replicated every XGBoost label. The Agentic AI was willing to disagree and did correct two XGBoost errors, both in the two lowest-confidence bands. However, on the 97 cases with parseable outputs from all three systems, accuracy dropped from 82.47\% for XGBoost to 68.04\% for the Agentic AI, a decrease of 14.43 percentage points; false positives increased from 4 to 18, while false negatives remained at 13.

\textbf{Contributions.} This paper makes the following contributions:
\begin{enumerate}
\item A three-way, same-case comparison of traditional ML, a tool-free Normal LLM, and a tool-using Agentic AI, in which the agent must add value on top of an already strong detector rather than replace a weak one.
\item A decision-impact evaluation framework that classifies every override as helpful (correction) or harmful (harm) and reports correction rate, harm rate, override precision, false-positive and false-negative changes, per-confidence-band and per-attack-class effects, output-format failures, and runtime, together with paired significance testing.
\item A deliberately confidence-stratified case sample covering five XGBoost confidence bands, which lets us ask \emph{where} review helps or hurts, not only whether it does on average.
\item A leakage-aware ML pipeline with full reporting of five baseline detectors on validation and held-out test data, establishing the strength of the detector being reviewed.
\item A base-rate analysis showing why unrestricted override authority is risky for reviewers of high-accuracy detectors, together with operational design recommendations.
\end{enumerate}

%=====================================================================
\section{Background and Related Work}\label{sec:related}
%=====================================================================
\subsection{Flow-Based ML Intrusion Detection}
CICIDS2017 \cite{sharafaldin2018cicids} is one of the most widely used flow-level NIDS benchmarks. It contains labeled benign traffic and attack families including denial of service (DoS Hulk, GoldenEye, slowloris, Slowhttptest), DDoS, port scanning, brute-force login (FTP-/SSH-Patator), web attacks, botnet traffic, infiltration, and Heartbleed. Tree ensembles such as random forests \cite{breiman2001rf} and gradient-boosted trees \cite{chen2016xgboost} perform very well on its tabular features, and combining machine learning with multidimensional OLAP analysis has likewise proven effective for mining large-scale tabular data in other domains \cite{leung2020covid}. The dataset also has known limitations: Engelen \emph{et al.} documented flow-construction and labeling artifacts \cite{engelen2021troubleshooting}, and methodological critiques warn that closed-world benchmarks can overstate real-world performance and that data snooping and spurious correlations are common in security ML \cite{sommer2010outside,arp2022dos}. We address these concerns by removing identifier-like fields, computing preprocessing statistics on training data only, and keeping the test partition out of model training and hyperparameter selection.

\subsection{Explainability for Intrusion Detection}
SHAP \cite{lundberg2017shap} attributes an individual prediction to additive feature contributions, and TreeSHAP computes them exactly and efficiently for tree ensembles \cite{lundberg2020trees}. SHAP is increasingly used to make NIDS alerts interpretable, and recent frameworks pass SHAP or LIME outputs to an LLM that turns them into natural-language explanations or mitigation advice \cite{baral2024iot}. In our study SHAP plays a similar role: it is the main channel through which the reviewer learns \emph{why} XGBoost decided as it did. Global importance (e.g., XGBoost gain) describes the model as a whole, whereas SHAP describes one prediction; a globally important feature need not drive a particular decision.

\subsection{LLMs and Agents for Intrusion Detection and SOC Work}
IDS-Agent \cite{li2024idsagent} is an LLM agent for explainable IoT intrusion detection whose core LLM reasons over observations and calls tools for preprocessing, ML classification, knowledge and memory retrieval, and result aggregation; it reports strong F1 on ACI-IoT and CIC-IoT and improved recall on zero-day attacks. XG-NID \cite{farrukh2025xgnid} fuses flow- and packet-level information in a heterogeneous graph neural network and uses an LLM to generate explanations; more broadly, AI-based fusion of heterogeneous sensor information has been shown to support deep supervised learning \cite{leung2019fusion}. Houssel \emph{et al.} \cite{houssel2024explainable} argue that LLMs are better suited to explaining network intrusions than to primary detection, and eX-NIDS \cite{houssel2026exnids} follows this direction by combining an existing NIDS, an LLM, and contextual cyber-threat intelligence to explain flagged NetFlows. CriticIDS \cite{hasan2026criticids} adds a separate LLM critique layer on top of AutoML model selection and SHAP attribution for IoT intrusion detection, and LLM-FPR \cite{jiang2026llmfpr} places LLM-based semantic reasoning and fact verification after an ensemble detector specifically to reduce false positives. GRIDAI \cite{li2025gridai} uses collaborating LLM agents to generate and repair signature-based rules for web attacks, with tool-based validation against hallucinated rules. At the system level, AgentSOC \cite{roy2026agentsoc} combines LLM-generated attack hypotheses with graph-based feasibility checks and risk-aware response ranking, NetMoniAI \cite{zambare2025netmoniai} coordinates decentralized traffic-analysis agents through a central controller, a design that echoes earlier work on optimizing distributed in-network processing and query routing in wireless sensor networks \cite{chatzimilioudis2013routing}, and MA-IDS \cite{islam2026maids} uses multiple retrieval-augmented LLM agents with a persistent experience library for IoT intrusion detection.

These studies show growing interest in LLMs and agents for NIDS explanation, critique, false-positive reduction, rule generation, monitoring, and detection. Our question is narrower and complementary: whether a tool-using LLM reviewer should be allowed to \emph{override} the label of an already high-accuracy ML detector, and whether its overrides produce more corrections than new errors when all systems are scored on the same cases. The contribution is therefore an empirical stress test and a decision-impact evaluation framework rather than a new detector.

\subsection{Reliability of LLM Reviewers}
Several lines of evidence suggest caution. Without external feedback, LLMs often fail to improve, and sometimes degrade, their own correct answers when asked to reconsider \cite{huang2024selfcorrect}. Verbalized LLM confidence tends to be overconfident and poorly calibrated \cite{xiong2024uncertainty}. Reasoning-acting loops and tool use \cite{yao2023react,schick2023toolformer} expand what an agent can observe and do, but do not by themselves guarantee that the added evidence is interpreted correctly. Research on automation bias and complacency shows that reviewers over- or under-weight automated advice in ways that depend strongly on base rates \cite{parasuraman2010complacency}. In intrusion detection, Axelsson's base-rate analysis showed that very low prevalence makes false alarms dominate unless the false-positive rate is extremely small \cite{axelsson2000base}, and SOC analysts report that high false-alarm volumes are a central operational burden \cite{alahmadi2022falsepositives}.

%=====================================================================
\section{Research Questions and Study Design}\label{sec:design}
%=====================================================================
The experiment is organized around three research questions:

\textbf{RQ1:} Which of the five traditional ML models is the strongest binary intrusion detector in the final CICIDS2017 experiment?

\textbf{RQ2:} On a predefined confidence-stratified subset, does the Normal LLM or the Agentic AI improve the final label compared with the original XGBoost decision?

\textbf{RQ3:} When the agent helps or hurts, is the behavior related to XGBoost confidence or to the original attack class?

\begin{figure*}[t]
\centering
\begin{tikzpicture}[
  box/.style={draw, rounded corners=2pt, align=center, font=\scriptsize, minimum height=0.95cm, inner sep=3pt, fill=gray!6},
  sm/.style={draw, rounded corners=2pt, align=center, font=\scriptsize, minimum height=0.55cm, inner sep=2pt, fill=gray!6, text width=1.35cm},
  hl/.style={box, fill=blue!8},
  ag/.style={box, fill=orange!12},
  arr/.style={-{Stealth[length=2mm]}, thick}]
\node[box, text width=1.55cm] (data) {Full CICIDS2017\\2,830,743 flows};
\node[box, text width=1.75cm, right=0.35cm of data] (clean) {Cleaning \& feature prep.\\binary target +\\attack family};
\node[box, text width=1.55cm, right=0.35cm of clean] (split) {Stratified split\\70/15/15\\(seed 123)};
\node[sm, right=0.6cm of split, yshift=1.36cm] (lr) {Logistic Regr.};
\node[sm, right=0.6cm of split, yshift=0.68cm] (rf) {Random Forest};
\node[sm, right=0.6cm of split] (dt) {Decision Tree};
\node[sm, right=0.6cm of split, yshift=-0.68cm] (nb) {Naive Bayes};
\node[sm, right=0.6cm of split, yshift=-1.36cm, fill=blue!8] (xgb) {XGBoost (selected)};
\node[hl, text width=1.7cm, right=0.45cm of dt] (final) {Final XGBoost\\train+val, 515 rds;\\held-out test};
\node[hl, text width=1.6cm, right=0.35cm of final] (evid) {Case evidence\\probability,\\confidence, SHAP};
\node[box, text width=1.45cm, right=0.5cm of evid, yshift=0.75cm] (nllm) {Normal LLM\\(no tools)};
\node[ag, text width=1.45cm, right=0.5cm of evid, yshift=-0.75cm] (agent) {Agentic AI\\(4 tools)};
\node[box, text width=1.75cm, right=0.45cm of evid, xshift=2.05cm] (eval) {Same-case eval.\\ML vs.\ Normal LLM\\vs.\ Agentic AI};
\draw[arr] (data) -- (clean); \draw[arr] (clean) -- (split);
\foreach \n in {lr,rf,dt,nb,xgb} \draw[arr] (split.east) -- (\n.west);
\draw[arr] (xgb.east) -| (final.south);
\draw[arr] (final) -- (evid);
\draw[arr] (evid.east) -- (nllm.west); \draw[arr] (evid.east) -- (agent.west);
\draw[arr] (nllm.east) -- (eval.west); \draw[arr] (agent.east) -- (eval.west);
\node[font=\scriptsize, align=center, below=0.25cm of eval, text width=2.6cm] (m) {correction, harm, confidence band, attack class, FP/FN, parse failures, runtime};
\draw[arr] (eval) -- (m);
\end{tikzpicture}
\caption{Experimental pipeline. Five baseline classifiers are evaluated and XGBoost is selected as the primary detector; the Normal LLM and the Agentic AI (same Qwen3-4B model) review its decisions on identical cases.}
\label{fig:pipeline}
\end{figure*}
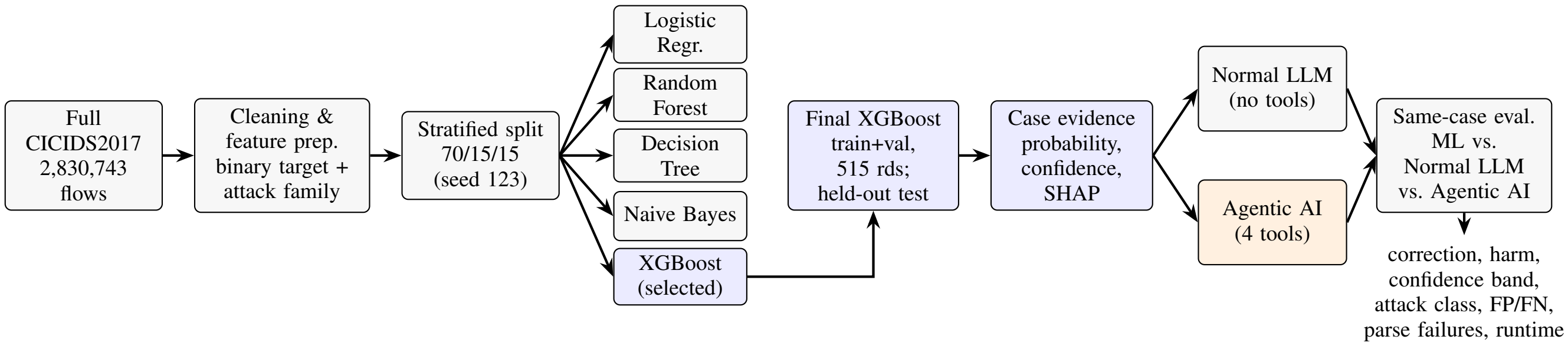

RQ1 identifies the detector to be reviewed, RQ2 tests whether a reasoning layer helps, and RQ3 looks for the conditions under which help or harm occurs. Fig.~\ref{fig:pipeline} summarizes the pipeline. Three design principles guided the final evaluation. \emph{Same cases for every system:} every comparison between ML, Normal LLM, and Agentic AI uses identical rows. \emph{No answer leakage:} ground-truth labels are stored for scoring but never shown to either reasoning layer. \emph{Frozen protocol:} prompts, output formats, parsing rules, and retry rules were fixed before the final-stage LLM evaluation and were not changed after the results were observed.

%=====================================================================
\section{Dataset and Preprocessing}\label{sec:data}
%=====================================================================
\subsection{CICIDS2017 and Class Imbalance}
The experiment uses all 2,830,743 flows of the CICIDS2017 flow dataset. Each row is one bidirectional flow described by numerical measurements of packet lengths, ports, header lengths, TCP window sizes, flag counts, and inter-arrival timing. The prediction target is binary (Attack vs.\ Benign), and the original traffic label is kept in a separate column so that results can be broken down by attack family (e.g., Bot, DoS Hulk, PortScan).

\begin{figure}[t]
\centering
\includegraphics[width=\columnwidth]{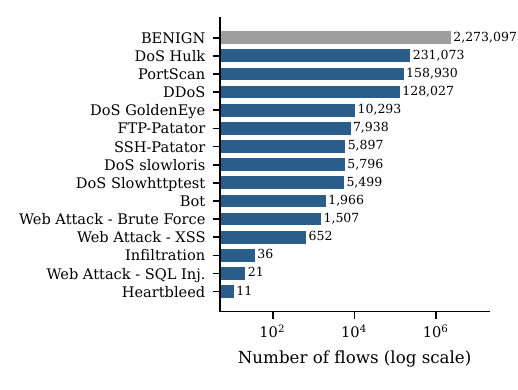}
\caption{CICIDS2017 traffic distribution (log scale). Benign flows dominate; several attack families have fewer than 2,000 flows.}
\label{fig:classdist}
\end{figure}

Fig.~\ref{fig:classdist} shows the class distribution. Benign traffic accounts for 2,273,097 flows (80.30\%) and the 14 attack classes for 557,646 flows (19.70\%). The attack classes are themselves highly skewed: DoS Hulk (8.16\%), PortScan (5.61\%), and DDoS (4.52\%) dominate, whereas Bot has 1,966 flows (0.069\%), Infiltration 36, SQL injection 21, and Heartbleed 11. Because always predicting Benign would already reach 80.30\% accuracy, we report precision, recall, F1, the Matthews correlation coefficient (MCC), false-positive rate (FPR), false-negative rate (FNR), and AUC alongside accuracy.

\subsection{Target Construction and Feature Hygiene}
The binary target maps \texttt{BENIGN} to 0 and every attack label to 1. The detector should learn traffic \emph{behavior}, not dataset bookkeeping, so labels, row IDs, source-file markers, flow identifiers, IP-address fields, and timestamps are removed from the predictor set; such identifiers can let a model memorize dataset-specific artifacts (for instance, which capture file or host produced a flow) and inflate evaluation scores without improving the detector \cite{arp2022dos}. Only numerical predictors are used. Two 64-bit integer columns (\texttt{fwd\_header\_length} and its duplicate \texttt{fwd\_header\_length\_duplicate\_1}) are converted to double precision before building the design matrices for XGBoost and \texttt{glmnet}, which avoids invalid or non-finite values during matrix construction.

\subsection{Leakage-Aware Imputation and Constant-Feature Removal}
CICIDS2017 contains missing and non-finite values (NA, NaN, $\pm\infty$), notably in rate features. All of them are treated as missing and replaced by the \emph{training-set median} of the feature, and the same training medians are applied to the training, validation, and test partitions; computing replacements from validation or test data would expose model preparation to evaluation data. Likewise, a feature that is constant across training rows cannot separate Attack from Benign, so constant features are identified on training data only and removed before modeling.

\subsection{Stratified 70/15/15 Split}
Earlier development work used an 80/20 train/test split; the final experiment uses separate training, validation, and test partitions (Table~\ref{tab:split}). Attack and benign rows are split separately at the row level with a fixed seed (123), so each partition keeps the class ratio of the full dataset. The validation set is used to select hyperparameters (e.g., the XGBoost stopping point) and to compare candidate models; the test set is excluded from training and tuning and is used only for the final evaluation, which makes the test result a cleaner estimate of performance on unseen rows of the same benchmark distribution.

\begin{table}[t]
\caption{Stratified Data Partitions}
\label{tab:split}
\centering
\setlength{\tabcolsep}{4pt}
\begin{tabular}{lrrrl}
\toprule
Partition & Attack & Benign & Total & Purpose \\
\midrule
Training   & 390,352 & 1,591,167 & 1,981,519 & Model training \\
Validation & 83,647  & 340,965   & 424,612   & Tuning / selection \\
Test       & 83,647  & 340,965   & 424,612   & Final evaluation \\
\midrule
Total      & 557,646 & 2,273,097 & 2,830,743 & \\
\bottomrule
\end{tabular}
\end{table}

%=====================================================================
\section{Detection Models and Explanations}\label{sec:models}
%=====================================================================
\subsection{Traditional Models}
\textbf{Logistic regression.} The simplest baseline models the log-odds of an attack as a linear function of the features, with ridge ($\ell_2$) regularization \cite{hoerl1970ridge} fitted by \texttt{glmnet} \cite{friedman2010glmnet}. The regularization strength $\lambda$ is selected by five-fold cross-validation on the training set; the model is evaluated on validation data and finally refitted on training plus validation data for the test run.

\textbf{Random forest.} A random forest \cite{breiman2001rf} averages many decorrelated decision trees; we use 300 trees and $\lfloor\sqrt{p}\rfloor$ candidate features per split, where $p$ is the number of predictors. Because the focus is the reasoning layer rather than the last fraction of a percent of baseline accuracy, no large search is performed.

\textbf{Decision tree.} A single CART tree recursively partitions the feature space into increasingly homogeneous regions. We use \texttt{rpart} in classification mode with Gini splitting, complexity parameter 0.001, minimum split size 100, minimum leaf size 30, maximum depth 20, and internal cross-validation disabled; class probabilities from the fitted tree are used for evaluation.

\textbf{Naive Bayes.} Naive Bayes models the class-conditional distribution of each feature under the assumption of conditional independence given the class. We use \texttt{e1071::naiveBayes} on the same training data and features, without hyperparameter tuning, and evaluate its raw class probabilities (with \texttt{eps} and \texttt{threshold} set to $10^{-9}$ at prediction).

\textbf{XGBoost.} XGBoost \cite{chen2016xgboost} builds trees sequentially, each fitting the residual errors of the ensemble so far, and is well suited to structured tabular data. Early stopping uses training and validation data only; the test set is never used to choose the number of boosting rounds. Once the best number of rounds is fixed, training and validation data are combined, a fresh model is trained for 515 rounds, and only then is the held-out test set scored.

\subsection{Row-Level Case Records}
For every test flow we save a stable row ID; the true binary label (for scoring only); the original traffic class; the XGBoost attack probability $p$; the XGBoost label; the ML confidence $c=\max(p,1-p)$; and whether XGBoost was correct. These records let the LLM stage recover exactly the same case and let us determine afterwards whether a reviewer changed a correct or an incorrect decision. The true label is never shown to the Normal LLM or the Agentic AI.

\subsection{Global Importance and Case-Level SHAP}
\begin{figure}[t]
\centering
\includegraphics[width=\columnwidth]{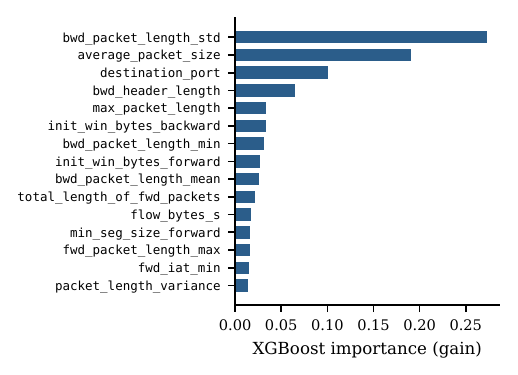}
\caption{Top-15 global XGBoost features by gain on the final model.}
\label{fig:importance}
\end{figure}

Global gain importance shows which features contributed most across the final XGBoost model; Fig.~\ref{fig:importance} lists the top 15. Backward packet-length standard deviation (gain 0.273) and average packet size (0.190) dominate, followed by destination port (0.101). SHAP values, in contrast, show which features pushed one specific prediction toward Attack or Benign. SHAP is computed for the selected test cases, and the reasoning layers receive the eight features with the largest absolute contributions; a positive value pushed the prediction toward Attack and a negative value toward Benign.

%=====================================================================
\section{Reasoning Layers and Evaluation Protocol}\label{sec:reasoning}
%=====================================================================
\subsection{Normal LLM Baseline}
The Normal LLM runs Qwen3-4B \cite{qwen3} locally. It receives a prepared case summary with the XGBoost prediction, the attack probability, the ML confidence, and the top SHAP contributions, cannot call tools, and is asked to classify the flow as Attack or Benign and to report a confidence. This condition separates changes caused by language-model reasoning in general from changes caused by tool use, providing a clean intermediate comparison between ML alone and the Agentic AI.

\subsection{Agentic AI}
The Agentic AI uses the same Qwen3-4B model but can request additional evidence through the four tools in Table~\ref{tab:tools}. Tools are evidence sources, not ground truth. The agent is instructed neither to overturn the ML label merely to appear helpful nor to trust XGBoost blindly, and its final response must contain a final label, an action (KEEP or OVERRIDE), and a confidence value.

\begin{table}[t]
\caption{Evidence Tools Available to the Agentic AI}
\label{tab:tools}
\centering
\footnotesize
\renewcommand{\arraystretch}{1.1}
\begin{tabular}{p{1.45cm}p{3.35cm}p{2.6cm}}
\toprule
Tool & Returns & Intended value / caveat \\
\midrule
ML evidence & XGBoost label, probability, confidence, top SHAP features & What the detector decided and why \\
Dataset statistics & Case feature values vs.\ benign and attack medians from final training data & Class-level context; medians are coarse \\
Similar cases & 10 nearest labeled cases from a fixed 50,000-case training reference pool, using the top-10 important features & Local labeled examples \\
Security knowledge & Short, cautious descriptions of broad attack behaviors & General context; one flow does not prove an attack \\
\bottomrule
\end{tabular}
\end{table}

\subsection{Deriving KEEP and OVERRIDE}
Rather than trusting the action string written by the agent, the analysis derives the action from the parsed final label: KEEP if it equals the XGBoost label and OVERRIDE otherwise. This avoids inconsistencies between an agent's stated action and its actual label.

\subsection{Confidence-Stratified Case Selection}
The agent experiment does \emph{not} use a random sample of the test set: XGBoost is wrong on only 0.066\% of test flows, so a random sample of 100 would very likely contain no errors to correct. Instead, 100 test cases are drawn across five XGBoost-confidence bands---$[0.5,0.6]$, $(0.6,0.7]$, $(0.7,0.8]$, $(0.8,0.9]$, and $(0.9,1.0]$---with 20 per band, according to a plan fixed before the final-stage LLM evaluation. This deliberately over-represents uncertain decisions so that low-, medium-, and high-confidence decisions can be compared. Consequently, the subset error rate is far higher than on the full test set, and subset results must not be read as estimates of full-test-set performance.

\subsection{Output Protocol, Parsing, and Retry Rules}
LLMs sometimes return answers whose meaning is clear to a human but which violate the required format. A strict protocol was fixed before the final experiment: the Normal LLM must end with \texttt{FINAL\_LABEL} and \texttt{CONFIDENCE} lines, and the agent with \texttt{FINAL\_LABEL}, \texttt{ACTION}, and \texttt{CONFIDENCE} lines, without Markdown. An unparseable label triggers one automatic retry; a case is \emph{never} retried because its prediction is wrong; a second failure is recorded as missing; and no row is edited after results are viewed. A checkpoint after each case lets an interrupted run (e.g., at case 74) resume without regenerating the 73 completed cases. Together these rules prevent selective reruns: an unfavorable agent decision is kept as data rather than regenerated in search of a better answer.

%=====================================================================
\section{Evaluation Metrics}\label{sec:metrics}
%=====================================================================
Let TP be attacks correctly detected, TN benign flows correctly recognized, FP benign flows wrongly flagged as Attack, and FN attacks wrongly labeled Benign. We report
\begin{align}
\mathrm{Acc} &= \frac{TP+TN}{TP+TN+FP+FN}, \quad
\mathrm{Prec} = \frac{TP}{TP+FP}, \\
\mathrm{Rec} &= \frac{TP}{TP+FN}, \quad
F_1 = \frac{2\,\mathrm{Prec}\cdot\mathrm{Rec}}{\mathrm{Prec}+\mathrm{Rec}}, \\
\mathrm{FPR} &= \frac{FP}{FP+TN}, \quad
\mathrm{FNR} = \frac{FN}{FN+TP},
\end{align}
and, for the ML models, $\mathrm{MCC}=(TP\cdot TN-FP\cdot FN)/\sqrt{D}$ with $D=(TP+FP)(TP+FN)(TN+FP)(TN+FN)$, which stays informative under class imbalance \cite{chicco2020mcc}. AUC is reported only for ML models that output continuous attack scores; it is not reported for the LLM conditions because self-reported LLM confidence is not treated as a calibrated attack probability \cite{xiong2024uncertainty}.

To measure the decision impact of a reviewer relative to ML, let $E$ be the set of cases where ML is wrong and $C$ the set where ML is correct. Then
\begin{align}
\text{Correction Rate} &= |\{i\in E: \text{reviewer correct}\}|\,/\,|E|, \\
\text{Harm Rate} &= |\{i\in C: \text{reviewer wrong}\}|\,/\,|C|, \\
\text{Override Precision} &= \#\text{corrections}\,/\,\#\text{overrides}.
\end{align}
Because the task is binary, every override of a wrong ML label is a correction and every override of a correct ML label is a harm. The pipeline also computes the relative false-positive change $(\mathrm{FP}_{\mathrm{ML}}-\mathrm{FP}_{\mathrm{agent}})/\mathrm{FP}_{\mathrm{ML}}$ and the analogous false-negative change; negative values denote increases. Proportions on the small subset are given with 95\% Wilson score intervals \cite{wilson1927probable}. Because ML and the agent label the same cases, their accuracies are compared with an exact McNemar test, i.e., a binomial test on the discordant pairs \cite{mcnemar1947note}. Runtime is measured as wall-clock time per case.

%=====================================================================
\section{Results}\label{sec:results}
%=====================================================================
\subsection{RQ1: Strongest Traditional Detector}
Table~\ref{tab:val} compares the five models on the validation set. XGBoost has the best accuracy, precision, F1, MCC, and AUC and the lowest FPR. Random forest is close but has more than twice as many false negatives (284 vs.\ 112). The decision tree is competitive (F1 0.988) but makes several times more errors than either ensemble, mostly false negatives (1,532). Logistic regression has high precision (0.956) but misses more than half of the attacks (FNR 0.550). Naive Bayes labels almost every flow as Attack: its recall is nearly perfect, but it flags 99.98\% of benign flows, giving an MCC of 0.004 and an AUC of 0.501, i.e., chance-level ranking. A likely cause is that \texttt{e1071} models each numeric feature with a single class-conditional Gaussian; on highly correlated, heavy-tailed flow features the independence assumption multiplies dozens of poorly fitting likelihoods and saturates the posterior. Model selection therefore rests on overall validation performance rather than recall alone. Validation therefore confirms the development-stage choice of XGBoost as the detector to be explained with SHAP and reviewed by the reasoning layers.

\begin{table*}[t]
\caption{Validation Results (424,612 Flows)}
\label{tab:val}
\centering
\footnotesize
\setlength{\tabcolsep}{4pt}
\begin{tabular}{lcccccccc rrrr}
\toprule
Model & Accuracy & Precision & Recall & F1 & MCC & FPR & FNR & AUC & TP & TN & FP & FN \\
\midrule
Logistic Regression & 0.887573 & 0.956126 & 0.449938 & 0.611918 & 0.610101 & 0.005065 & 0.550062 & 0.962898 & 37,636 & 339,238 & 1,727 & 46,011 \\
Naive Bayes         & 0.197175 & 0.197022 & 0.999916 & 0.329182 & 0.004364 & 0.999757 & 0.000084 & 0.500638 & 83,640 & 83 & 340,882 & 7 \\
Decision Tree       & 0.995226 & 0.994008 & 0.981685 & 0.987808 & 0.984870 & 0.001452 & 0.018315 & 0.992889 & 82,115 & 340,470 & 495 & 1,532 \\
Random Forest       & 0.998813 & 0.997368 & 0.996605 & 0.996986 & 0.996247 & 0.000645 & 0.003395 & 0.999936 & 83,363 & 340,745 & 220 & 284 \\
XGBoost             & \textbf{0.999249} & \textbf{0.997528} & 0.998661 & \textbf{0.998094} & \textbf{0.997627} & \textbf{0.000607} & 0.001339 & \textbf{0.999975} & 83,535 & 340,758 & 207 & 112 \\
\bottomrule
\end{tabular}
\end{table*}

For the final test evaluation, each model was refitted on the combined training and validation data and evaluated once on the 424,612 held-out test flows (Table~\ref{tab:test}). XGBoost makes only 280 errors, 188 false positives and 92 false negatives, corresponding to 99.9341\% accuracy, 99.7755\% precision, 99.8900\% recall, 99.8327\% F1, 0.9979 MCC, and 0.99998 AUC. Random forest is also very strong but has more false positives (224) and false negatives (237). The decision tree reaches 99.55\% accuracy and 98.84\% F1 with 451 false positives and 1,481 false negatives, logistic regression misses 45,776 attacks, and naive Bayes again flags almost all benign traffic (340,853 false positives).

\begin{table*}[t]
\caption{Final Test Results on Held-Out Test Flows (424,612 Flows; Models Refit on Training + Validation)}
\label{tab:test}
\centering
\footnotesize
\setlength{\tabcolsep}{4pt}
\begin{tabular}{lcccccccc rrrr}
\toprule
Model & Accuracy & Precision & Recall & F1 & MCC & FPR & FNR & AUC & TP & TN & FP & FN \\
\midrule
Logistic Regression & 0.888065 & 0.955759 & 0.452748 & 0.614435 & 0.612032 & 0.005141 & 0.547252 & 0.963304 & 37,871 & 339,212 & 1,753 & 45,776 \\
Naive Bayes         & 0.197232 & 0.197026 & 0.999857 & 0.329184 & 0.004307 & 0.999672 & 0.000143 & 0.500669 & 83,635 & 112 & 340,853 & 12 \\
Decision Tree       & 0.995450 & 0.994541 & 0.982295 & 0.988380 & 0.985580 & 0.001323 & 0.017705 & 0.993052 & 82,166 & 340,514 & 451 & 1,481 \\
Random Forest       & 0.998914 & 0.997322 & 0.997167 & 0.997244 & 0.996568 & 0.000657 & 0.002833 & 0.999940 & 83,410 & 340,741 & 224 & 237 \\
XGBoost             & \textbf{0.999341} & \textbf{0.997755} & 0.998900 & \textbf{0.998327} & \textbf{0.997917} & \textbf{0.000551} & 0.001100 & \textbf{0.999980} & 83,555 & 340,777 & 188 & 92 \\
\bottomrule
\end{tabular}
\end{table*}

Across the full test distribution, XGBoost is wrong on only about 0.066\% of flows. This number frames the rest of the study: a reviewer applied to naturally occurring traffic is roughly 1,500 times more likely to meet a correct XGBoost decision than an error, so it has far more opportunities for a harmful override than for a correction.

\textbf{Answer to RQ1.} Among the five traditional models, XGBoost is the strongest detector, with 99.9341\% accuracy, 99.8327\% F1, 0.9979 MCC, and 0.99998 AUC on the held-out test set.

\subsection{Output Parseability and the Common Subset}
The Normal LLM produced a parseable final label for all 100 selected cases and the Agentic AI for 97. Seven agent responses also lacked a parseable confidence, although some still contained a usable label. Consistent with the pre-specified protocol, these responses were not manually converted into labels even when a human could infer their meaning. Scoring ML on 100 cases and the agent on a different 97 would bias the comparison, so all three systems are compared on the same 97 rows. The three missing agent labels fell in the two lowest confidence bands (one in $[0.5,0.6]$ and two in $(0.6,0.7]$). The 97 common cases contain 39 attack and 58 benign flows.

\subsection{RQ2: Three-System Comparison}
\begin{figure}[t]
\centering
\includegraphics[width=\columnwidth]{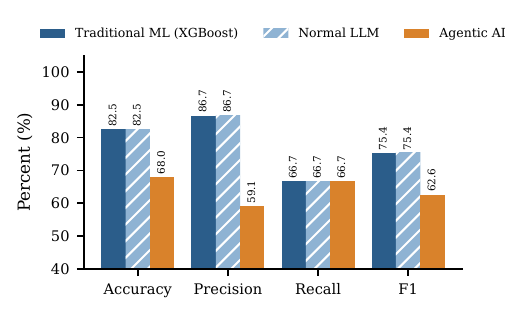}
\caption{Accuracy, precision, recall, and F1 of the three systems on the 97 common cases. The Normal LLM reproduces XGBoost exactly; the Agentic AI has lower accuracy and precision, while recall is unchanged.}
\label{fig:three}
\end{figure}

The Normal LLM reproduced the XGBoost label in all 100 selected cases: it never changed an Attack prediction to Benign or vice versa. Consequently, XGBoost and the Normal LLM have identical confusion matrices and metrics on the common subset (Table~\ref{tab:three} and Fig.~\ref{fig:three}).

\begin{table}[t]
\caption{Three-System Comparison on the 97 Common Cases}
\label{tab:three}
\centering
\setlength{\tabcolsep}{2.7pt}
\begin{tabular}{lcccccrrrr}
\toprule
System & Acc. & Prec. & Rec. & F1 & FPR & TP & TN & FP & FN \\
\midrule
XGBoost     & 0.8247 & 0.8667 & 0.6667 & 0.7536 & 0.0690 & 26 & 54 & 4 & 13 \\
Normal LLM  & 0.8247 & 0.8667 & 0.6667 & 0.7536 & 0.0690 & 26 & 54 & 4 & 13 \\
Agentic AI  & 0.6804 & 0.5909 & 0.6667 & 0.6265 & 0.3103 & 26 & 40 & 18 & 13 \\
\bottomrule
\end{tabular}
\end{table}

XGBoost and the Normal LLM reach 82.47\% accuracy (95\% Wilson CI 73.7--88.8\%) and 75.36\% F1; the Agentic AI reaches 68.04\% accuracy (CI 58.2--76.5\%) and 62.65\% F1. Recall is identical (66.67\%, FNR 0.333), so the entire difference comes from false positives: 4 for XGBoost versus 18 for the agent, which raises the FPR on benign cases from 6.9\% to 31.0\% and lowers precision from 86.67\% to 59.09\%.

\subsection{Corrections and Harms}
Table~\ref{tab:impact} decomposes the agent's decision impact. Of the 17 cases in which XGBoost was wrong, the agent corrected 2 (correction rate 11.76\%, CI 3.3--34.3\%). Of the 80 cases in which XGBoost was right, it changed 16 into errors (harm rate 20.00\%, CI 12.7--30.0\%). Only 2 of its 18 overrides (11.11\%) were helpful. Because both systems label the same cases, the 18 discordant pairs (2 favoring the agent, 16 favoring XGBoost) can be tested directly: the exact McNemar test gives $p=0.0013$, so random variation alone is unlikely to explain the paired difference on this subset.

\begin{table}[t]
\caption{Agentic AI Decision Impact Relative to XGBoost (97 Cases)}
\label{tab:impact}
\centering
\begin{tabular}{lrr}
\toprule
Measurement & Value & 95\% Wilson CI \\
\midrule
XGBoost errors reviewed           & 17 & -- \\
XGBoost errors corrected          & 2  & -- \\
Correction rate                   & 11.76\% & 3.3--34.3\% \\
Correct XGBoost cases reviewed    & 80 & -- \\
Correct XGBoost cases harmed      & 16 & -- \\
Harm rate                         & 20.00\% & 12.7--30.0\% \\
Total overrides                   & 18 & -- \\
Override precision                & 11.11\% & 3.1--32.8\% \\
Exact McNemar test ($b{=}2$, $c{=}16$) & $p=0.0013$ & -- \\
\bottomrule
\end{tabular}
\end{table}

\subsection{False Positives and False Negatives}
On the 97 cases, the relative false-positive change is $(4-18)/4=-3.5$, i.e., false positives \emph{increased} by 350\% over the four-FP XGBoost baseline. False negatives stayed at 13 for both systems, a 0\% change that hides movement in both directions: the agent fixed two missed Bot attacks but relabeled two correctly detected attacks (one DoS Hulk and one Bot flow) as Benign. The remaining 14 harmful overrides were benign flows escalated to Attack, 24.1\% (CI 15.0--36.5\%) of the 58 benign cases. Table~\ref{tab:harms} lists all 16 harmful overrides.

\begin{table}[t]
\caption{All 16 Harmful Overrides (XGBoost Correct, Agentic AI Wrong). NA = Agent Confidence Not Parseable}
\label{tab:harms}
\centering
\footnotesize
\setlength{\tabcolsep}{3pt}
\begin{tabular}{rlllcc}
\toprule
Row ID & True & XGBoost & Agent & XGB conf. & Agent conf. \\
\midrule
520334  & Benign   & Benign & Attack & 0.5604 & 0.9500 \\
508409  & Benign   & Benign & Attack & 0.5066 & 0.5066 \\
485645  & Benign   & Benign & Attack & 0.5910 & 0.6000 \\
460643  & Benign   & Benign & Attack & 0.6945 & 0.8500 \\
466796  & Benign   & Benign & Attack & 0.6296 & 0.7000 \\
308538  & Benign   & Benign & Attack & 0.6155 & NA \\
40801   & Benign   & Benign & Attack & 0.7302 & 0.8500 \\
14782   & Benign   & Benign & Attack & 0.7334 & 0.8500 \\
2465717 & DoS Hulk & Attack & Benign & 0.7823 & 0.7500 \\
1120320 & Benign   & Benign & Attack & 0.7001 & 0.9200 \\
272391  & Benign   & Benign & Attack & 0.7606 & NA \\
311036  & Benign   & Benign & Attack & 0.7051 & NA \\
1230109 & Benign   & Benign & Attack & 0.8736 & 0.8700 \\
626895  & Bot      & Attack & Benign & 0.8888 & 0.8500 \\
1048411 & Benign   & Benign & Attack & 0.8149 & 0.7500 \\
2396603 & Benign   & Benign & Attack & 0.9999992 & 0.8500 \\
\bottomrule
\end{tabular}
\end{table}

\textbf{Answer to RQ2.} No, not in the tested configuration. The Normal LLM exactly follows XGBoost and therefore neither improves nor degrades the final labels. The Agentic AI changes decisions, but most overrides are harmful; on the 97 common cases, accuracy drops from 82.47\% to 68.04\%.

\subsection{RQ3: Effect of XGBoost Confidence}
\begin{figure*}[t]
\centering
\includegraphics[width=0.92\textwidth]{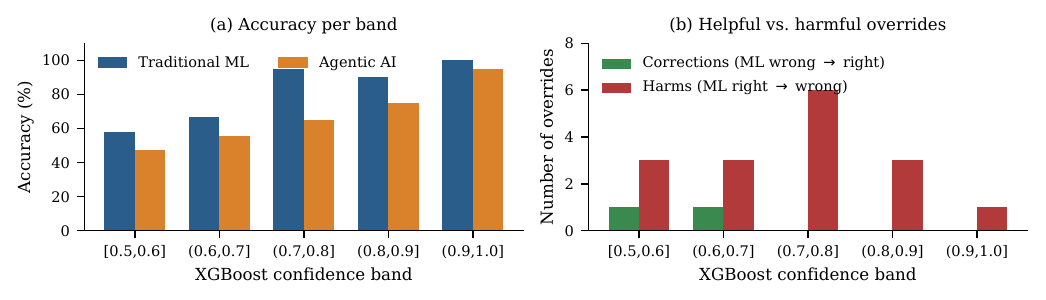}
\caption{Behavior by XGBoost confidence band. (a) The Agentic AI is less accurate than XGBoost in all five bands. (b) Both corrections occur in the two lowest bands, but in each of those bands harms outnumber corrections three to one.}
\label{fig:bands}
\end{figure*}

Table~\ref{tab:bands} and Fig.~\ref{fig:bands} break the results down by XGBoost confidence band. The agent underperforms XGBoost in every band. Both corrections occur in the two lowest-confidence bands, supporting the intuition that uncertain decisions offer the most room for useful review: 14 of the 17 XGBoost errors in the subset lie there. Yet even in these bands, harms outnumber corrections three to one (3 vs.\ 1 in each). The largest decline is in the $(0.7,0.8]$ band, where XGBoost is correct on 19 of 20 cases and the agent on only 13 (95\% vs.\ 65\%); six of the 16 harms occur there. In the highest-confidence band XGBoost is correct on all 20 cases, so there is nothing to fix, yet the agent still turns one correct decision into an error.

\begin{table}[t]
\caption{Results by XGBoost Confidence Band (97 Common Cases)}
\label{tab:bands}
\centering
\setlength{\tabcolsep}{3pt}
\begin{tabular}{lrrrrrrr}
\toprule
Band & $n$ & XGB err. & Corr. & XGB ok & Harm & XGB acc. & Agent acc. \\
\midrule
$[0.5,0.6]$ & 19 & 8 & 1 & 11 & 3 & 57.9\% & 47.4\% \\
$(0.6,0.7]$ & 18 & 6 & 1 & 12 & 3 & 66.7\% & 55.6\% \\
$(0.7,0.8]$ & 20 & 1 & 0 & 19 & 6 & 95.0\% & 65.0\% \\
$(0.8,0.9]$ & 20 & 2 & 0 & 18 & 3 & 90.0\% & 75.0\% \\
$(0.9,1.0]$ & 20 & 0 & 0 & 20 & 1 & 100.0\% & 95.0\% \\
\midrule
Total & 97 & 17 & 2 & 80 & 16 & 82.5\% & 68.0\% \\
\bottomrule
\end{tabular}
\end{table}

\subsection{RQ3: Effect of Attack Class}
Table~\ref{tab:class} breaks attack cases down by family. Bot is the only class with a positive accuracy difference. XGBoost correctly identifies 6 of 19 Bot flows in the subset (all 13 XGBoost false negatives in the subset are Bot flows), while the agent identifies 7 of 19: it fixes two Bot false negatives but harms one correctly classified Bot flow, a net gain of one case. DoS GoldenEye and PortScan are unchanged, and DoS Hulk becomes slightly worse because one correct Attack decision is changed to Benign. With only 19 Bot cases, we do not claim that agentic review is generally better for Bot detection; this is a hypothesis for a targeted follow-up experiment.

\begin{table}[t]
\caption{Attack-Class Analysis (Attack Cases in the Common Subset)}
\label{tab:class}
\centering
\begin{tabular}{lrccc}
\toprule
Attack class & Cases & XGB acc. & Agent acc. & Difference \\
\midrule
Bot           & 19 & 0.3158 & 0.3684 & $+0.0526$ \\
DoS GoldenEye & 3  & 1.0000 & 1.0000 & $0.0000$ \\
PortScan      & 2  & 1.0000 & 1.0000 & $0.0000$ \\
DoS Hulk      & 15 & 1.0000 & 0.9333 & $-0.0667$ \\
\bottomrule
\end{tabular}
\end{table}

\textbf{Answer to RQ3.} Corrections occur only in the two lowest-confidence bands and in the Bot class, but harm is present in every confidence band and dominates overall. Most harms are benign flows wrongly escalated to Attack, and they are most frequent in the medium-confidence $(0.7,0.8]$ band.

\subsection{Agent Self-Reported Confidence and Runtime}
The agent's reported confidence is not treated as a calibrated probability, and the data show why. The two helpful overrides carry confidences of 0.75 and 0.95, while the 13 harmful overrides with a parseable confidence range from 0.5066 to 0.95 (median 0.85, higher than one of the helpful overrides). In the most striking case, row 2396603, XGBoost correctly labeled a flow Benign with confidence 0.9999992, and the agent overrode it to Attack with a self-reported confidence of 0.85. High self-reported confidence is therefore not sufficient justification for trusting an override.

\begin{figure}[t]
\centering
\includegraphics[width=\columnwidth]{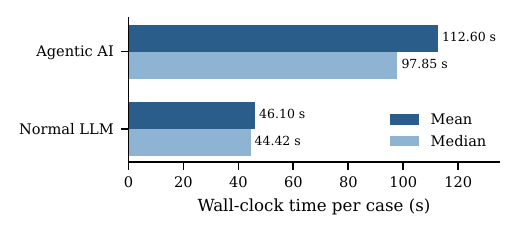}
\caption{Wall-clock time per reviewed case on the local Qwen3-4B deployment.}
\label{fig:runtime}
\end{figure}

The reasoning layers are also computationally expensive (Fig.~\ref{fig:runtime}). The Normal LLM takes a mean of 46.10\,s (median 44.42\,s) per case and the Agentic AI 112.60\,s (median 97.85\,s), about 2.4 times as long on average. At these latencies, reviewing every flow is impractical, and any deployment would require selective review.

%=====================================================================
\section{Discussion}\label{sec:discussion}
%=====================================================================
\subsection{Why Did More Tools Not Produce Better Decisions?}
The experiment was not designed to isolate causes, so the following are hypotheses consistent with the data rather than established findings. \emph{The detector is already very strong:} XGBoost uses all numerical features jointly and was trained on nearly 2.4 million labeled flows, so the agent's evidence is largely a coarser view of information the detector has already exploited; improving on it requires recognizing when the coarser view is \emph{more} informative, which is intrinsically difficult. \emph{Class-level medians are coarse:} the attack median pools very different families (e.g., volumetric DoS and low-rate Bot traffic), so a benign flow can sit closer to it on some features and invite a spurious ``looks like an attack'' conclusion. \emph{Neighbors are most ambiguous where review is needed:} low- and medium-confidence decisions lie near the decision boundary, where nearest labeled neighbors in a ten-feature projection of a 50,000-case pool are likely to be mixed. \emph{Security knowledge may prime suspicion:} descriptions of attack behavior may shift judgment on borderline benign flows toward Attack, which is consistent with 14 of 16 harms being Benign$\rightarrow$Attack escalations, although other explanations are possible. \emph{The reasoning model is small:} a 4B-parameter local model was chosen deliberately to reflect privacy-preserving, on-premise deployment, and may lack the numerical reasoning needed to weigh partially conflicting evidence. The Normal LLM's perfect agreement with XGBoost suggests that, without tools, the model defers; with tools, it becomes willing to disagree but not reliably right.

\subsection{A Base-Rate View of Override Authority}
The confidence-stratified subset intentionally contains many ML errors (17.5\%) to give the agent opportunities to help; on the full test set the error rate is far lower. With $N$ reviewed flows, detector error rate $e$, correction rate $r_c$, and harm rate $r_h$, an always-on reviewer is net-beneficial, assuming corrections and harms have equal cost, only if $r_c\,e\,N > r_h\,(1-e)\,N$, i.e.,
\begin{equation}
r_h < r_c \cdot \frac{e}{1-e}.
\end{equation}
For the test set, $e=280/424{,}612\approx 6.6\times10^{-4}$. Even if the agent achieved its observed 11.76\% correction rate on every XGBoost error, it would need a harm rate below about $7.8\times10^{-5}$ on correct decisions, fewer than one harm per roughly 12,900 correct decisions, to break even. The observed harm rate was 20\% on the stratified subset, and even in the highest-confidence band, where XGBoost made no errors, the agent harmed 1 of 20 cases (5\%, CI 0.9--23.6\%). This calculation is illustrative, because correction and harm rates on the full test distribution were not measured and are expected to vary by confidence band; nonetheless, it shows that the bar for unrestricted override authority is extremely high, echoing the classic base-rate argument for intrusion detection \cite{axelsson2000base}.

\subsection{Operational Implications}
For strong detectors, an agent appears more useful as an \emph{adviser} than as an unrestricted final classifier. The following designs are future work rather than changes made after seeing the results: (i) let the agent explain SHAP values, dataset statistics, and similar cases to a human analyst without changing the detector label; (ii) allow an override only under predefined conditions, such as low ML confidence combined with agreement among several independent evidence sources; (iii) use the agent to draft investigation notes even when it does not control the final label; and (iv) because false positives and false negatives carry different operational costs \cite{alahmadi2022falsepositives}, optimize an explicit utility rather than treating all label errors as equal. Given mean latencies of 46.10\,s (Normal LLM) and 112.60\,s (Agentic AI) per case, any such reviewer must also be applied selectively, for example to a predetermined subset of alerts.

More broadly, the study's most transferable contribution is methodological. An agent's explanation can sound convincing while its decisions make the system worse. Reporting at least correction rate, harm rate, and override precision alongside aggregate accuracy, on the same cases for every system and under a protocol fixed in advance, gives a more complete evaluation of LLM-in-the-loop security systems.

%=====================================================================
\section{Threats to Validity and Limitations}\label{sec:limits}
%=====================================================================
\emph{Dataset validity.} CICIDS2017 is a controlled benchmark generated in 2017, not modern production traffic, and it has documented labeling and flow-construction issues \cite{engelen2021troubleshooting}. Results may not transfer to current networks, encrypted traffic, or other datasets.

\emph{Row-level splitting and correlated flows.} The split is stratified at the row level rather than separated by capture session, host, or attack scenario, so correlated flows from the same underlying traffic can appear in different partitions. Removing identifier-like fields limits direct memorization of dataset bookkeeping but does not ensure statistical independence between training and test flows. The reported test performance should therefore be read as performance on a held-out portion of the CICIDS2017 benchmark, not as evidence of generalization to new network environments. The ML results also come from a single stratified split (seed 123); variability across alternative splits or seeds was not evaluated.

\emph{Sample size and sampling design.} The agent was evaluated on 100 selected cases, 97 of them common to all systems. Confidence intervals are wide, per-band results rest on 18--20 cases, and per-class results on as few as two. The subset is confidence-stratified and not representative of the full test distribution, so subset accuracies must not be read as deployment accuracies.

\emph{Single reasoning model and configuration.} Only Qwen3-4B was evaluated, with one prompt design and one tool set; larger models, different prompting, or better-calibrated tools could behave differently. Run-to-run variability of LLM outputs was not assessed.

\emph{Tool design.} The tools were intentionally simple: class-level medians, nearest neighbors in a fixed reduced feature space, and generic security descriptions. Family-specific statistics, calibrated neighbor voting, and retrieval over richer context (e.g., payloads or host history) were not tested.

\emph{Missing outputs and binary framing.} Three agent labels were unparseable and seven agent confidences were missing; strict parsing avoids subjective relabeling but slightly reduces the sample and excludes cases from the two lowest bands. All attacks are pooled into one class, and a multi-class or family-aware review might change both the evidence and the agent's behavior.

%=====================================================================
\section{Conclusion and Future Work}\label{sec:conclusion}
%=====================================================================
This paper asked whether an agentic AI reviewer can improve the decisions of a strong ML intrusion detector. On the full CICIDS2017 dataset, XGBoost was the strongest of five traditional models, reaching 99.9341\% accuracy and 0.99998 AUC on the held-out test set. On 97 confidence-stratified cases scored identically for all systems, a tool-free Normal LLM simply followed XGBoost, while a tool-using Agentic AI built on the same model was more willing to challenge it, but most of those challenges were wrong. The agent corrected 2 of 17 XGBoost errors and harmed 16 of 80 correct decisions, reducing accuracy from 82.47\% to 68.04\%, increasing false positives from 4 to 18, leaving false negatives unchanged, underperforming XGBoost in every confidence band, and taking about 2.4 times longer per case than the Normal LLM.

These results do not show that agentic AI can never help intrusion detection: the agent fixed two errors in low-confidence cases and slightly improved the small 19-case Bot subset, although that subset is too small to support a general claim. What they show, in the tested configuration, is that tool access, explanations, and additional reasoning are not by themselves sufficient to justify giving an agent final override authority over a high-accuracy detector. Future work will test larger and multiple reasoning models, family-aware and better-calibrated evidence tools, gated override policies restricted to low-confidence alerts, cost-sensitive objectives that weigh false positives and false negatives differently, targeted experiments on hard classes such as Bot, and more recent datasets and production-like traffic, all using the correction-and-harm framework introduced here.

\section*{Acknowledgment}
This research was supported in part by the National Science Foundation (NSF) under Awards \#1946442 and \#2623278, as well as the U.S. Department of Energy (DOE) under Grant \#DE-CR0000046.


\begin{thebibliography}{00}
\bibitem{li2024idsagent} Y. Li, Z. Xiang, N. D. Bastian, D. Song, and B. Li, ``IDS-Agent: An LLM agent for explainable intrusion detection in IoT networks,'' in \emph{NeurIPS 2024 Workshop on Open-World Agents}, 2024.
\bibitem{roy2026agentsoc} J. Roy and S. K. Singh, ``AgentSOC: A multi-layer agentic AI framework for security operations automation,'' in \emph{Proc. 5th IEEE Int. Conf. AI in Cybersecurity (ICAIC)}, Houston, TX, USA, 2026.
\bibitem{li2025gridai} J. Li, Y. Chai, L. Du, C. Duan, H. Yan, and Z. Gu, ``GRIDAI: Generating and repairing intrusion detection rules via collaboration among multiple LLM-based agents,'' arXiv:2510.13257, 2025.
\bibitem{farrukh2025xgnid} Y. A. Farrukh, S. Wali, I. Khan, and N. D. Bastian, ``XG-NID: Dual-modality network intrusion detection using a heterogeneous graph neural network and large language model,'' \emph{Expert Systems with Applications}, p. 128089, 2025.
\bibitem{houssel2024explainable} P. R. Houssel, P. Singh, S. Layeghy, and M. Portmann, ``Towards explainable network intrusion detection using large language models,'' in \emph{Proc. IEEE/ACM Int. Conf. Big Data Computing, Applications and Technologies (BDCAT)}, 2024, pp. 67--72.
\bibitem{baral2024iot} S. Baral, S. Saha, and A. Haque, ``An adaptive end-to-end IoT security framework using explainable AI and LLMs,'' arXiv:2409.13177, 2024.
\bibitem{sharafaldin2018cicids} I. Sharafaldin, A. H. Lashkari, and A. A. Ghorbani, ``Toward generating a new intrusion detection dataset and intrusion traffic characterization,'' in \emph{Proc. 4th Int. Conf. Information Systems Security and Privacy (ICISSP)}, 2018, pp. 108--116.
\bibitem{engelen2021troubleshooting} G. Engelen, V. Rimmer, and W. Joosen, ``Troubleshooting an intrusion detection dataset: The CICIDS2017 case study,'' in \emph{Proc. IEEE Security and Privacy Workshops (SPW)}, 2021, pp. 7--12.
\bibitem{sommer2010outside} R. Sommer and V. Paxson, ``Outside the closed world: On using machine learning for network intrusion detection,'' in \emph{Proc. IEEE Symp. Security and Privacy}, 2010, pp. 305--316.
\bibitem{arp2022dos} D. Arp \emph{et al.}, ``Dos and don'ts of machine learning in computer security,'' in \emph{Proc. 31st USENIX Security Symp.}, 2022, pp. 3971--3988.
\bibitem{chen2016xgboost} T. Chen and C. Guestrin, ``XGBoost: A scalable tree boosting system,'' in \emph{Proc. 22nd ACM SIGKDD Int. Conf. Knowledge Discovery and Data Mining}, 2016, pp. 785--794.
\bibitem{breiman2001rf} L. Breiman, ``Random forests,'' \emph{Machine Learning}, vol. 45, no. 1, pp. 5--32, 2001.
\bibitem{hoerl1970ridge} A. E. Hoerl and R. W. Kennard, ``Ridge regression: Biased estimation for nonorthogonal problems,'' \emph{Technometrics}, vol. 12, no. 1, pp. 55--67, 1970.
\bibitem{friedman2010glmnet} J. Friedman, T. Hastie, and R. Tibshirani, ``Regularization paths for generalized linear models via coordinate descent,'' \emph{Journal of Statistical Software}, vol. 33, no. 1, pp. 1--22, 2010.
\bibitem{lundberg2017shap} S. M. Lundberg and S.-I. Lee, ``A unified approach to interpreting model predictions,'' in \emph{Advances in Neural Information Processing Systems (NeurIPS)}, 2017, pp. 4765--4774.
\bibitem{lundberg2020trees} S. M. Lundberg \emph{et al.}, ``From local explanations to global understanding with explainable AI for trees,'' \emph{Nature Machine Intelligence}, vol. 2, no. 1, pp. 56--67, 2020.
\bibitem{qwen3} A. Yang \emph{et al.}, ``Qwen3 technical report,'' arXiv:2505.09388, 2025.
\bibitem{yao2023react} S. Yao \emph{et al.}, ``ReAct: Synergizing reasoning and acting in language models,'' in \emph{Proc. Int. Conf. Learning Representations (ICLR)}, 2023.
\bibitem{schick2023toolformer} T. Schick \emph{et al.}, ``Toolformer: Language models can teach themselves to use tools,'' in \emph{Advances in Neural Information Processing Systems (NeurIPS)}, 2023.
\bibitem{huang2024selfcorrect} J. Huang \emph{et al.}, ``Large language models cannot self-correct reasoning yet,'' in \emph{Proc. Int. Conf. Learning Representations (ICLR)}, 2024.
\bibitem{xiong2024uncertainty} M. Xiong \emph{et al.}, ``Can LLMs express their uncertainty? An empirical evaluation of confidence elicitation in LLMs,'' in \emph{Proc. Int. Conf. Learning Representations (ICLR)}, 2024.
\bibitem{parasuraman2010complacency} R. Parasuraman and D. H. Manzey, ``Complacency and bias in human use of automation: An attentional integration,'' \emph{Human Factors}, vol. 52, no. 3, pp. 381--410, 2010.
\bibitem{axelsson2000base} S. Axelsson, ``The base-rate fallacy and the difficulty of intrusion detection,'' \emph{ACM Trans. Information and System Security}, vol. 3, no. 3, pp. 186--205, 2000.
\bibitem{alahmadi2022falsepositives} B. A. Alahmadi, L. Axon, and I. Martinovic, ``99\% false positives: A qualitative study of SOC analysts' perspectives on security alarms,'' in \emph{Proc. 31st USENIX Security Symp.}, 2022, pp. 2783--2800.
\bibitem{wilson1927probable} E. B. Wilson, ``Probable inference, the law of succession, and statistical inference,'' \emph{Journal of the American Statistical Association}, vol. 22, no. 158, pp. 209--212, 1927.
\bibitem{mcnemar1947note} Q. McNemar, ``Note on the sampling error of the difference between correlated proportions or percentages,'' \emph{Psychometrika}, vol. 12, no. 2, pp. 153--157, 1947.
\bibitem{houssel2026exnids} P. R. B. Houssel, S. Layeghy, P. Singh, and M. Portmann, ``eX-NIDS: A framework for explainable network intrusion detection leveraging large language models,'' \emph{Computers and Electrical Engineering}, vol. 129, p. 110826, 2026, doi: 10.1016/j.compeleceng.2025.110826.
\bibitem{hasan2026criticids} T. Hasan and S. Tasnim, ``CriticIDS: LLM-augmented intrusion detection with AutoML and explainability for IoT networks,'' in \emph{Proc. 50th IEEE Annual Computers, Software, and Applications Conf. (COMPSAC)}, Madrid, Spain, 2026, pp. 1379--1384, doi: 10.1109/COMPSAC69091.2026.00183.
\bibitem{jiang2026llmfpr} S. Jiang, ``LLM-FPR: Large language model-based false positive reduction framework for network intrusion detection,'' in \emph{Proc. 6th Int. Symp. Computer Technology and Information Science (ISCTIS)}, 2026, pp. 1110--1115, doi: 10.1109/ISCTIS70043.2026.11572627.
\bibitem{zambare2025netmoniai} P. Zambare, V. N. Thanikella, N. P. Kottur, S. A. Akula, and Y. Liu, ``NetMoniAI: An agentic AI framework for network security \& monitoring,'' in \emph{Proc. 3rd Int. Conf. Artificial Intelligence, Blockchain, and Internet of Things (AIBThings)}, 2025, doi: 10.1109/AIBThings66987.2025.11296159.
\bibitem{islam2026maids} M. S. Islam, L. G. Jaimes, and A. S. Dina, ``MA-IDS: Multi-agent RAG framework for IoT network intrusion detection with an experience library,'' arXiv:2604.05458, 2026.
\bibitem{chicco2020mcc} D. Chicco and G. Jurman, ``The advantages of the Matthews correlation coefficient (MCC) over F1 score and accuracy in binary classification evaluation,'' \emph{BMC Genomics}, vol. 21, no. 1, p. 6, 2020.
\bibitem{leung2020covid} C. K. Leung, Y. Chen, C. S. H. Hoi, S. Shang, and A. Cuzzocrea, ``Machine learning and OLAP on big COVID-19 data,'' in \emph{Proc. IEEE Int. Conf. Big Data (BigData)}, 2020, pp. 5118--5127.
\bibitem{leung2019fusion} C. K. Leung, P. Braun, and A. Cuzzocrea, ``AI-based sensor information fusion for supporting deep supervised learning,'' \emph{Sensors}, vol. 19, no. 6, p. 1345, 2019.
\bibitem{chatzimilioudis2013routing} G. Chatzimilioudis, A. Cuzzocrea, D. Gunopulos, and N. Mamoulis, ``A novel distributed framework for optimizing query routing trees in wireless sensor networks via optimal operator placement,'' \emph{J. Comput. Syst. Sci.}, vol. 79, no. 3, pp. 349--368, 2013.
\end{thebibliography}
\end{document}